\documentclass[twocolumn]{aastex701}

\usepackage{amsmath}
\usepackage{color}  
\usepackage{soul}       
\usepackage[normalem]{ulem}
 
\begin{document}

\title{Exploring the relationship between solar spicules and photospheric swirls}

\correspondingauthor{Hui Tian}
\email{huitian@pku.edu.cn}

\author[0000-0002-6641-8034]{Yuhang Gao}
\affiliation{School of Earth and Space Sciences, Peking University, Beijing, 100871, People's Republic of China}
\affiliation{Centre for mathematical Plasma Astrophysics, Department of Mathematics, KU Leuven, Celestijnenlaan 200B bus 2400, B-3001 Leuven, Belgium}
\email{yh\_gao@pku.edu.cn}

\author[0009-0008-8972-2726]{Quan Xie}
\affiliation{National Key Laboratory of Deep Space Exploration, School of Earth and Space Sciences, University of Science and Technology of China, Hefei 230026, China}
\affiliation{CAS Center for Excellence in Comparative Planetology/CAS Key Laboratory of Geospace Environment/Mengcheng National Geophysical Observatory, University of Science and Technology of China, Hefei, 230026, China}
\email{}

\author[0000-0002-1369-1758]{Hui Tian}
\affiliation{School of Earth and Space Sciences, Peking University, Beijing, 100871, People's Republic of China}
\email{huitian@pku.edu.cn}

\author[0000-0001-9628-4113]{Tom Van Doorsselaere}
\affiliation{Centre for mathematical Plasma Astrophysics, Department of Mathematics, KU Leuven, Celestijnenlaan 200B bus 2400, B-3001 Leuven, Belgium}
\email{}

\author[0009-0003-1469-236X]{Fangfang Qiao}
\affiliation{School of Earth and Space Sciences, Peking University, Beijing, 100871, People's Republic of China}
\email{}

\author[0000-0002-2265-1803]{Jiajia Liu}
\affiliation{National Key Laboratory of Deep Space Exploration, School of Earth and Space Sciences, University of Science and Technology of China, Hefei 230026, China}
\affiliation{CAS Center for Excellence in Comparative Planetology/CAS Key Laboratory of Geospace Environment/Mengcheng National Geophysical Observatory, University of Science and Technology of China, Hefei, 230026, China}
\email{}

\author[0000-0003-3439-4127]{Robertus Erd\'{e}lyi}
\affiliation{Gyula Bay Zolt\'an Solar Observatory (GSO), Hungarian Solar Physics Foundation (HSPF), Pet\H{o}fi t\'er 3, Gyula, H-5700, Hungary}
\affiliation{Solar Physics and Space Plasma Research Centre (SP2RC), School of Mathematical and Physical Sciences, University of Sheffield, Hicks Building, Hounsfield Road, Sheffield, S3 7RH, UK}
\affiliation{Department of Astronomy, E\"otv\"os Lor\'and University, 1/A P\'azm\'any P\'eter s\'et\'any, H-1117 Budapest, Hungary}
\email{}




\begin{abstract}

Spicules are ubiquitous jet-like features in the solar chromosphere and are believed to play an important role in transporting mass and energy into the solar corona. Various mechanisms have been proposed to address their formation. One proposed scenario suggests that ubiquitous photospheric vortex motions, or swirls, can drive upward plasma flows that develop into chromospheric spicules. However, direct observational evidence for this scenario remains elusive. In this study, we statistically investigate the
relationship between spicules and photospheric swirls using high-resolution photospheric (TiO band) and
chromospheric (H$\alpha$ blue wing, -0.8~\AA) observations from the Goode Solar Telescope at Big Bear Solar Observatory.
Swirls in the photosphere are automatically detected from the TiO datasets, and
their possible associations with overlying spicules observed in the H$\alpha$ line wing are examined visually. We analyze 300 swirl
events, among which 32 show a potential association with chromospheric spicules. In 23 cases, a spicule appears concurrently with or shortly after the onset of the swirl, suggesting that the spicule may be driven by the swirl. In the remaining nine cases, the associated spicules exhibit rotational or lateral motions correlated with swirls observed near their footpoints. A Monte Carlo experiment is performed to verify the statistical significance of these associations. Our results can be seen as observational evidence for a connection between spicules and photospheric swirls, consistent with the scenario in which photospheric vortex motions contribute to spicule formation.

\end{abstract}



\section{Introduction} \label{sec:intro}

Solar spicules are ubiquitous, jet-like plasma structures observed in the chromosphere. Classical spicules typically have lifetimes of 1--12~min and exhibit rise-and-fall motions with velocities of 15--40~km s$^{-1}$ \citep{DePontieu2004,Zaqarashvili2009,Tsiropoula2012}. Later observations reported another population with much higher speeds ($\sim$100~km~s$^{-1}$) and shorter lifetimes, often less than 1~min \citep[e.g.,][]{DePontieu2007}. Spicules can be observed both at the solar limb \citep{Bate2022,DePontieu2007} and on the solar disk. On the disk, their rapidly evolving counterparts often appear as short-lived, elongated absorption features in the H$\alpha$ blue wing, commonly referred to as rapid blueshifted excursions (RBEs; e.g., \citealp{RvdV2009,Kuridze2015DYNAMICSRAPID}). 

Spicules have also long been considered a potential channel for transporting mass and energy from the lower solar atmosphere into the corona and may therefore contribute to coronal heating and solar wind acceleration \citep[e.g.,][]{DePontieu2011,Skirvin2024ModellingConnection,Dey2026,Ni2026EnergyMass}. This possibility is further supported by observations showing that spicular plasma can be heated to transition-region and even coronal temperatures \citep{Tian2014,Pereira2014,Samanta2019,Bose2025}.

A variety of mechanisms have been proposed to account for the generation of spicules. These include shock waves associated with $p$-mode oscillations \citep{DePontieu2004,Dey2022}, Alfv\'{e}n-wave-driven processes \citep{Iijima2017,Liu2019NC,Scalisi2021propagation,Scalisi2021reflection,Scalisi2023}, the release of amplified magnetic tension \citep{Sykora2017}, and magnetic reconnection \citep[e.g.,][]{Yurchyshyn2013,Samanta2019}.
Recent radiative MHD modeling combined with observations suggests that shock compression and small-scale magnetic reconnection can jointly generate groups of spicules and transport mass and energy into coronal holes \citep{Ni2026EnergyMass,LiJin2026}. 
Distinguishing among these mechanisms observationally remains challenging because of the small spatial scales, short lifetimes, and highly dynamic nature of spicules. Nevertheless, high-resolution observations have begun to provide direct constraints on their generation. For example, \citet{Samanta2019}, using observations from the 1.6-m Goode Solar Telescope (GST; \citealp{Cao2010}) at the Big Bear Solar Observatory (BBSO), reported strong observational evidence that magnetic reconnection in the lower solar atmosphere can generate spicules. More recently, \cite{Dong2026} also reported spicule generation through minifilament eruptions.

An alternative generation mechanism involves photospheric swirls or vortex flows, which are also ubiquitous in the lower atmosphere \citep[see][for a recent review]{Tziotziou2023}. Photospheric vortical motions can perturb magnetic flux tubes rooted in intergranular lanes, providing a possible means of transferring energy and angular momentum upward. Such motions are also frequently discussed in connection with torsional Alfv\'{e}n waves or pulses propagating along magnetic flux tubes \citep[e.g.,][]{Jess2009,Liu2019NC,Scalisi2021propagation,Scalisi2021reflection,Scalisi2023,Kuniyoshi2025,Morton2025NA}. Analytical and numerical studies have shown that vortical motions or Alfv\'{e}n waves/pulses can generate field-aligned plasma flows through Lorentz forces and nonlinear effects \citep{Shibata1985,Kitiashvili2013,Scalisi2021propagation,Scalisi2023,Gong2026FormationDynamics}. These results provide a theoretical basis for a possible connection between photospheric swirls and chromospheric spicules.

Observational evidence for such a connection, however, remains elusive. Several studies have found that photospheric swirls can extend into the chromosphere and are accompanied by upward Doppler velocities \citep{Park2016,Tziotziou2018,Shetye2019}, suggesting that photospheric swirls may impact the overlying chromosphere. In a case study, \citet{Diaz-Castillo2024} reported upward motions and RBE signatures associated with a photospheric swirl, and interpreted the upflow as a result of acoustic shocks. More recently, \citet{Qi2025} found that photospheric swirls occur more frequently and exhibit stronger expansion in regions rich in H$\alpha$ spicules. These studies suggest a relationship between photospheric swirls and chromospheric jet-like activity, but an event-by-event statistical association between individual photospheric swirls and spicules has yet to be established. 

In this Letter, we investigate the relationship between spicules and photospheric swirls using simultaneous high-resolution TiO and H$\alpha$ $-0.8$~\AA\ observations obtained with BBSO/GST. Photospheric swirls are automatically identified from the TiO observations, and a consecutive sample of 300 events is examined for spatially and temporally associated spicule signatures in the H$\alpha$ blue wing. We further perform Monte Carlo experiments to assess whether the observed associations can be explained by chance coincidence. Our analysis provides statistical observational constraints on the proposed coupling between photospheric vortical motions and chromospheric spicules.


\section{Observation and Swirl Detection}\label{sec:obs}

\begin{figure*}
	\centering
	\includegraphics[width=1\linewidth]{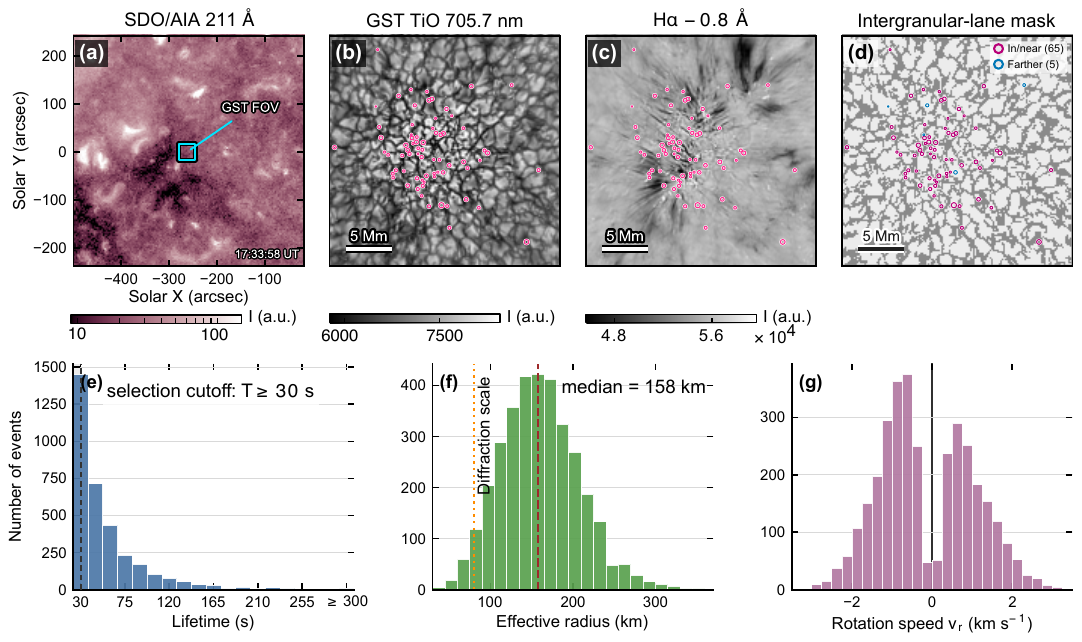}
	\caption{Overview of the observations and properties of the detected photospheric swirls. (a) SDO/AIA 211~\AA\ image at 17:33:58~UT on 2018 August 6. The cyan box outlines the GST field of view (FOV). (b) GST TiO 705.7~nm image of the photosphere and (c) the co-aligned H$\alpha$ $-0.8$~\AA\ image sampling the chromosphere. The circles mark the swirls present at this time, with each circle plotted using the measured effective radius of the corresponding swirl. (d) Intergranular-lane mask derived from the TiO images, with lanes shown in dark gray. Magenta circles denote swirls located in or within one effective radius of an intergranular lane, while blue circles mark those located farther away. (e)--(g) Distributions of the lifetime, effective radius, and signed event-averaged rotation speed, respectively, for the full catalog of tracked swirls. The lifetime distribution is truncated at 30~s by the event-selection criterion. The red dashed line in panel (f) marks the median effective radius, while the vertical black line in panel (g) indicates zero rotation speed. The orange dotted line in (f) marks the TiO diffraction scale, $1.22\lambda/D\simeq0.111''$ (81 km), as a reference spatial resolution.}
	\label{fig:1}
\end{figure*}

The GST data were obtained on 2018 August 6. We analyze the time interval from 17:33 UT to 17:59 UT, covering a region centered at approximately ($-260^{\prime\prime}$, $2^{\prime\prime}$) on the Sun. To provide the large-scale coronal context, we use a 211~\AA\ image from the Atmospheric Imaging Assembly (AIA; \citealp{Lemen2012}) onboard the Solar Dynamics Observatory (SDO; \citealp{Pesnell2012}), as shown in Figure \ref{fig:1}(a). The GST field of view (FOV), outlined by the cyan box, is located near the boundary of a coronal hole.

The GST TiO 705.7 nm images sample the photosphere with a cadence of 15 s and a pixel size of $0.034^{\prime\prime}$, while the H$\alpha$ blue-wing images at $-0.8$~\AA\ sample the chromosphere with a cadence of 2.65 s and a pixel size of $0.029^{\prime\prime}$. The seeing conditions were generally good during the selected interval. The TiO and H$\alpha$ image sequences were aligned and destretched to reduce residual distortions caused by atmospheric seeing. The same GST dataset was previously used by \citet{Gao2021} to investigate sausage-mode magnetoacoustic waves in photospheric bright points.

The TiO images are used to identify photospheric swirls (Figure \ref{fig:1}(b)). The FOV is centered on a network region characterized by groups of photospheric bright points. 
The co-aligned H$\alpha$ $-0.8$~\AA\ images reveal numerous thin, elongated absorption features (Figure \ref{fig:1}(c)). Such features are commonly identified as rapid blueshifted excursions (RBEs), which are generally regarded as the on-disk counterparts of solar spicules \citep{RvdV2009,Samanta2019}. The simultaneous and co-aligned TiO and H$\alpha$ observations thus provide an opportunity to investigate the spatial and temporal relationship between photospheric swirls and chromospheric spicules.

To automatically identify photospheric swirls and characterize their properties, we first applied the SUVEL code \citep{Liu2025} to derive horizontal velocity fields from the TiO intensity image sequences. Swirls were then identified from the derived velocity fields using the Automated Swirl Detection Algorithm (ASDA; \citealp{Liu2019ASDA,Xie2025method}). SUVEL is based on shallow U-Net models trained with synthetic observations from three-dimensional radiative magnetohydrodynamic (MHD) simulations and has recently been validated against observational data \citep{Xie2026}. This approach provides an alternative to conventional tracking techniques such as Fourier local correlation tracking (FLCT; \citealp{FLCT2008}), which has been widely used to infer photospheric horizontal flows but may have limitations in recovering small-scale vortical motions \citep{Liu2025,Turkay2026}. Specifically, in SUVEL, three intensity images at \(t_i-\Delta t\), \(t_i\), and \(t_i+\Delta t\) are used to estimate the velocity field at the central time \(t_i\). With the TiO cadence of \(\Delta t=15\) s, each estimate therefore uses an input sequence spanning 30 s. The reconstructed velocity fields were assigned to the central-frame timestamps and supplied to ASDA for swirl identification.

The number of swirls identified in each TiO frame ranges from 108 to 222, corresponding to an instantaneous number density of 0.173--0.358 Mm$^{-2}$. However, these values should be regarded as approximate lower limits, because the number of detected swirls is sensitive to the image contrast and sharpness and therefore varies with the seeing conditions. The detected population thus represents only a subset of the photospheric swirls present in the FOV. To select more robust events for further analysis, we require a swirl to persist for at least two frames, corresponding to a lifetime of $\geq30$ s. Hereafter, we refer to events satisfying this criterion as ``valid swirls" and restrict the subsequent analysis to this population. Similar lifetime criteria have been adopted in previous studies \citep[e.g.,][]{Liu2019NC,Xie2025observation}.

The spatial distribution of the valid swirls is illustrated in Figure \ref{fig:1}(b)--(d). Most of the detected swirls are located in or near intergranular lanes, particularly in the network region, consistent with previous observations \citep[e.g.,][]{VargasDominguez2011,Liu2019NC}. To quantify this spatial preference, we identify intergranular lanes from the TiO images using the granule-detection routine in \texttt{sunkit-image}\footnote{https://docs.sunpy.org/projects/sunkit-image/en/stable/code\_ref/granule.html}. We classify a swirl as being close to an intergranular lane when its center lies within one effective radius of the lane mask. As illustrated in Figure \ref{fig:1}(d), approximately 88\% of the valid swirls are located in or close to intergranular lanes. This strong spatial preference is explicitly taken into account in the Monte Carlo experiments described in Section \ref{sec:MC}.

Across the 108 TiO frames, ASDA yields a total of 16,980 frame-by-frame swirl detections. Tracking these detections in time and applying the lifetime criterion described above results in 3382 valid swirl events. Figure \ref{fig:1}(e)--(g) summarizes their statistical properties, including lifetime, effective radius, and event-averaged signed rotation speed. 

The lifetime distribution is strongly skewed toward shorter-lived events, with progressively fewer swirls at longer lifetimes. The effective radius has a median value of 158 km, comparable to the characteristic width of photospheric intergranular lanes \citep[e.g.,][]{Crockett2010}. 
We note that the diffraction scale for TiO passband is $\sim$0.111" (81 km), and 3.6\% of the detected swirls have an effective radius less than that. However, the diffraction scale is not a strict lower limit on the effective radius returned by ASDA. A swirl with a radius below this scale may still have a diameter exceeding it. Nevertheless, the sizes and velocity structures of the smallest detected swirls are less securely constrained.

The signed rotation-speed distribution shows a slight excess of clockwise events (corresponding to the negative values). The clockwise and counterclockwise populations nevertheless have similar characteristic rotation speeds, with mean values of $-1.04$ and $1.02$ km s$^{-1}$, respectively. Given the small spatial scales of these swirls and the near-equatorial location of the FOV, we do not attribute the modest directional asymmetry to the Coriolis force. It is also worthing noting that the precision of the inferred rotation speeds depends on the spatial resolution, temporal sampling, and image quality \citep{Liu2025}. However, a dataset-specific velocity uncertainty or minimum reliably measurable rotation speed has not been calibrated for the present SUVEL-based analysis.

Overall, the statistical properties of the detected swirls are broadly consistent with those reported in previous studies \citep[e.g.,][]{Giagkiozis2018,Liu2019NC,Xie2025observation,McClure2026}. Quantitative differences in characteristic sizes, lifetimes, and velocities can arise from differences in spatial and temporal resolution, data quality, and detection methods. The origin of the slight preference in rotation direction is beyond the scope of the present study.

\section{Results}\label{sec:res}

\begin{figure}
	\centering
	\includegraphics[width=1\linewidth]{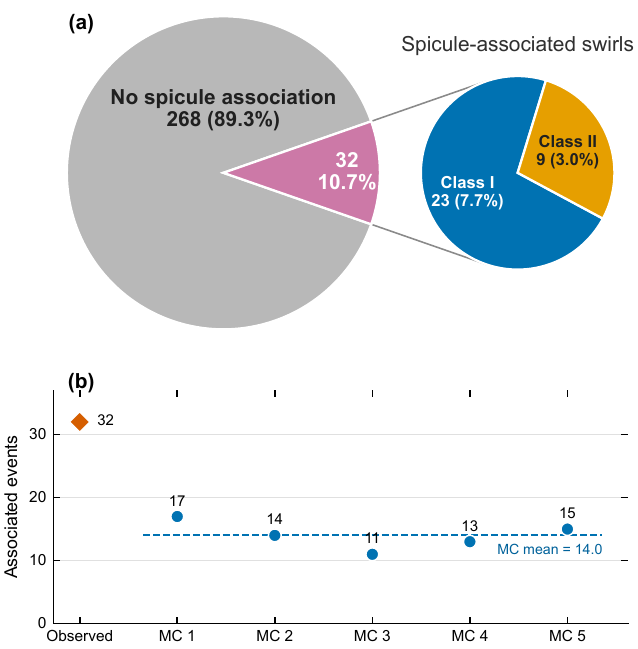}
	\caption{Statistical relationship between photospheric swirls and spicules. (a) Classification of a consecutive sample of 300 detected swirls. Of these, 268 (89.3\%) show no identifiable spicule association, while 32 (10.7\%) are spatio-temporally associated with H$\alpha$ blue-wing spicule signatures. The enlarged pie chart separates the associated events into Class~I, comprising 23 cases (7.7\% of the full sample), and Class~II, comprising 9 cases (3.0\%). (b) Observed number of swirl--spicule associations (orange diamond) compared with five Monte Carlo experiments (blue circles). The Monte Carlo experiments yield 11--17 associations, with a mean of 14.0 indicated by the blue dashed line, substantially below the 32 associations found in the observations.}
	\label{fig:2}
\end{figure}

In this section, we examine the possible associations between the detected photospheric swirls and spicules. Spicules observed in the H$\alpha$ blue wing are highly dynamic and frequently appear as clusters of overlapping, rapidly evolving structures, making reliable automated identification and tracking difficult. We therefore selected a consecutive sample of 300 valid photospheric swirls and visually inspected the co-aligned TiO and H$\alpha$ image sequences for possible spicule associations. Among these 300 swirls, 32 (10.7\%) show identifiable spatial and temporal associations with chromospheric spicule signatures. Based on their temporal relationship and apparent dynamics, these events are further divided into two classes, hereafter referred to as Class I and Class II. This classification describes only the apparent relationships between swirls and spicules identified in the present study and is unrelated to the conventional division of spicules into Type I and Type II.

To quantify the spatial proximity, we manually marked the apparent spicule footpoints and measured their projected separations from the ASDA swirl centers. The separations range from approximately 44 to 491~km, with a median of 160~km ($0.221\arcsec$); about 80\% are below $0.5\arcsec$. These measurements characterize the spatial proximity and remain subject to uncertainties in footpoint identification and image co-alignment.

Class I comprises 23 events (7.7\% of the full sample). In these cases, a spicule-like H$\alpha$ absorption feature appears or becomes enhanced concurrently with or shortly after the detection of a photospheric swirl, with its apparent footpoint located close to the swirl. We therefore require two conditions for a Class I association: (1) the onset or enhancement of the H$\alpha$ feature occurs at or after the detected onset of the swirl, within the uncertainty imposed by the observational cadence and swirl-detection procedure; and (2) the swirl is spatially located close to the apparent footpoint of the associated spicule. The temporal ordering in these events is consistent with the possibility that the photospheric vortical motion contributes to the formation or enhancement of the overlying spicule.

Class II comprises the remaining 9 events (3.0\%). These events also show a close spatial correspondence between a photospheric swirl and the apparent footpoint of a spicule, but the chromospheric feature is already present before the detected onset of the swirl. During the lifetime of the swirl, however, the associated H$\alpha$ structure exhibits apparent lateral or rotational motion that is temporally correlated with the photospheric swirl. Such cases also suggest a close association between spicules and photospheric swirls, particularly in the form of a possible upward transfer of angular momentum from swirls to the overlying spicules. The statistical classification of the 300 examined swirls is summarized in Figure \ref{fig:2}(a).

\begin{figure*}
	\centering
	\includegraphics[width=1\linewidth]{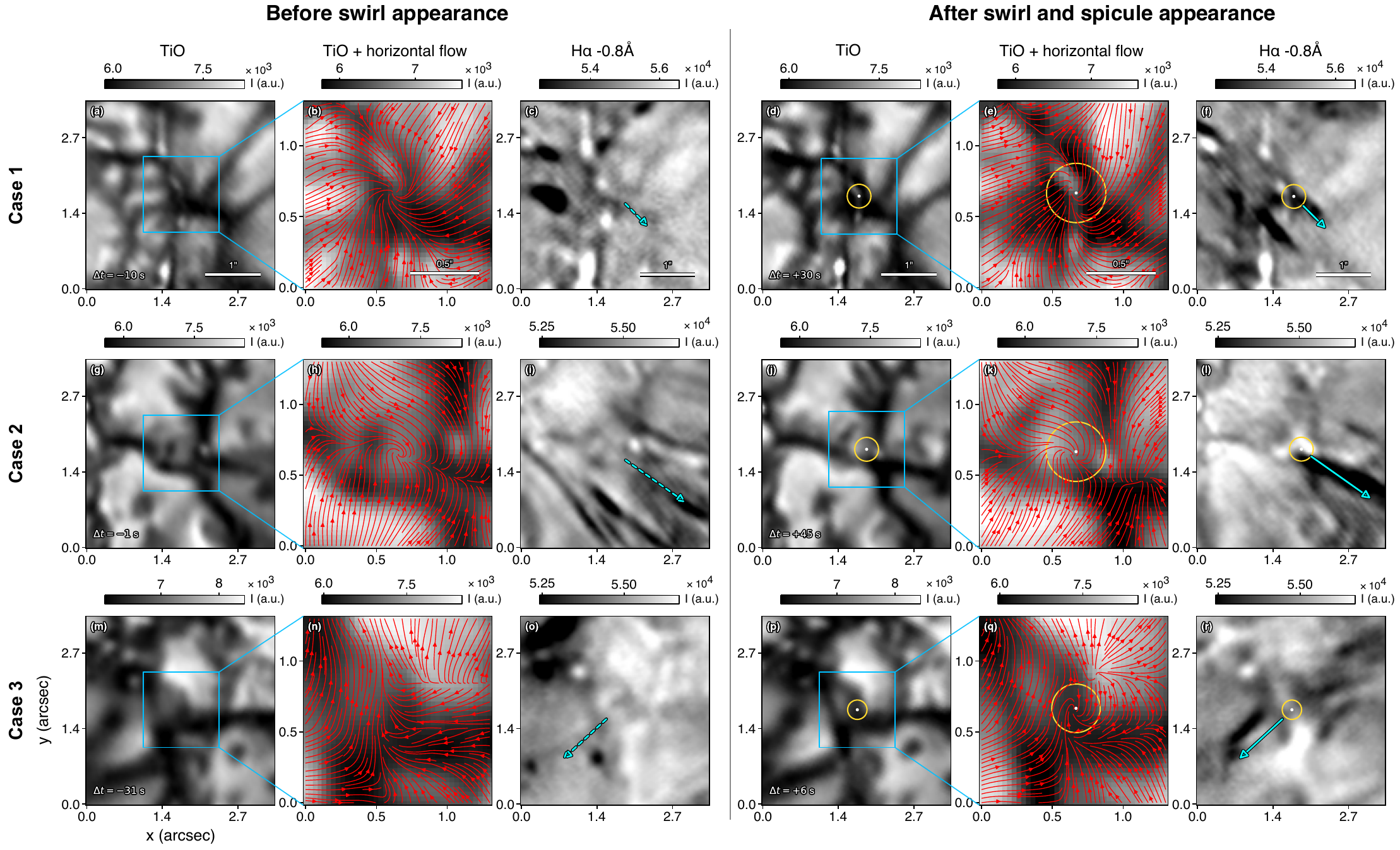}
	\caption{Three representative Class I events. The top, middle, and bottom rows show Cases 1--3. The left three columns show the photospheric and chromospheric conditions before the appearance of the swirls and associated spicules, whereas the right three columns show the subsequent states, in which a spicule appears or becomes enhanced either concurrently with or shortly after the detection of the corresponding swirl. For each time step, the panels display the TiO intensity image, an enlarged TiO image overlaid with streamlines of the horizontal velocity field derived using SUVEL, and the co-aligned H$\alpha$ $-0.8$~\AA\ intensity image. The white dots and yellow circles mark the centers and effective radii of the swirls identified by ASDA, respectively. The solid cyan arrows mark the directions of the swirl-associated spicules. The dashed cyan arrows in the left H$\alpha$ panels indicate, for reference, the directions of the spicules that subsequently appear. Here, $t_0$ denotes the first time at which each swirl satisfies the ASDA detection criteria, and the labeled times are relative to $t_0$. A 4-s animation (Movie~1) shows the temporal evolution of these three cases including the TiO intensity, its zoomed-in view with velocity streamlines, and H$\alpha$ $-0.8$~\AA\ intensity.}
	\label{fig:3}
\end{figure*}

Figure \ref{fig:3} presents three representative Class I events, with each row corresponding to one event. In Cases 1 and 2, the horizontal velocity fields in panels (b) and (h), respectively, already exhibit vortex-like patterns before the swirls formally satisfy the ASDA detection criteria. The actual onset of the photospheric vortical motions may therefore precede the ASDA-defined onset time. Nevertheless, this uncertainty does not affect our temporal classification, as the vortical motions are already present before the associated spicule signatures become visible.

In all three cases, a new spicule-like absorption feature appears or becomes enhanced in the H$\alpha$ blue wing concurrently with or shortly after the detection of the swirl, with its apparent footpoint located close to the swirl position marked by the yellow circle. This spatial and temporal correspondence suggests a possible connection between photospheric swirls and the formation or enhancement of spicules as mentioned above. In Cases 1 and 2, the associated spicules extend toward the lower right, whereas in Case 3, the spicule extends toward the lower left. The complete temporal evolution of these events is shown in the accompanying animation (Movie~1).

\begin{figure*}
	\centering
	\includegraphics[width=1\linewidth]{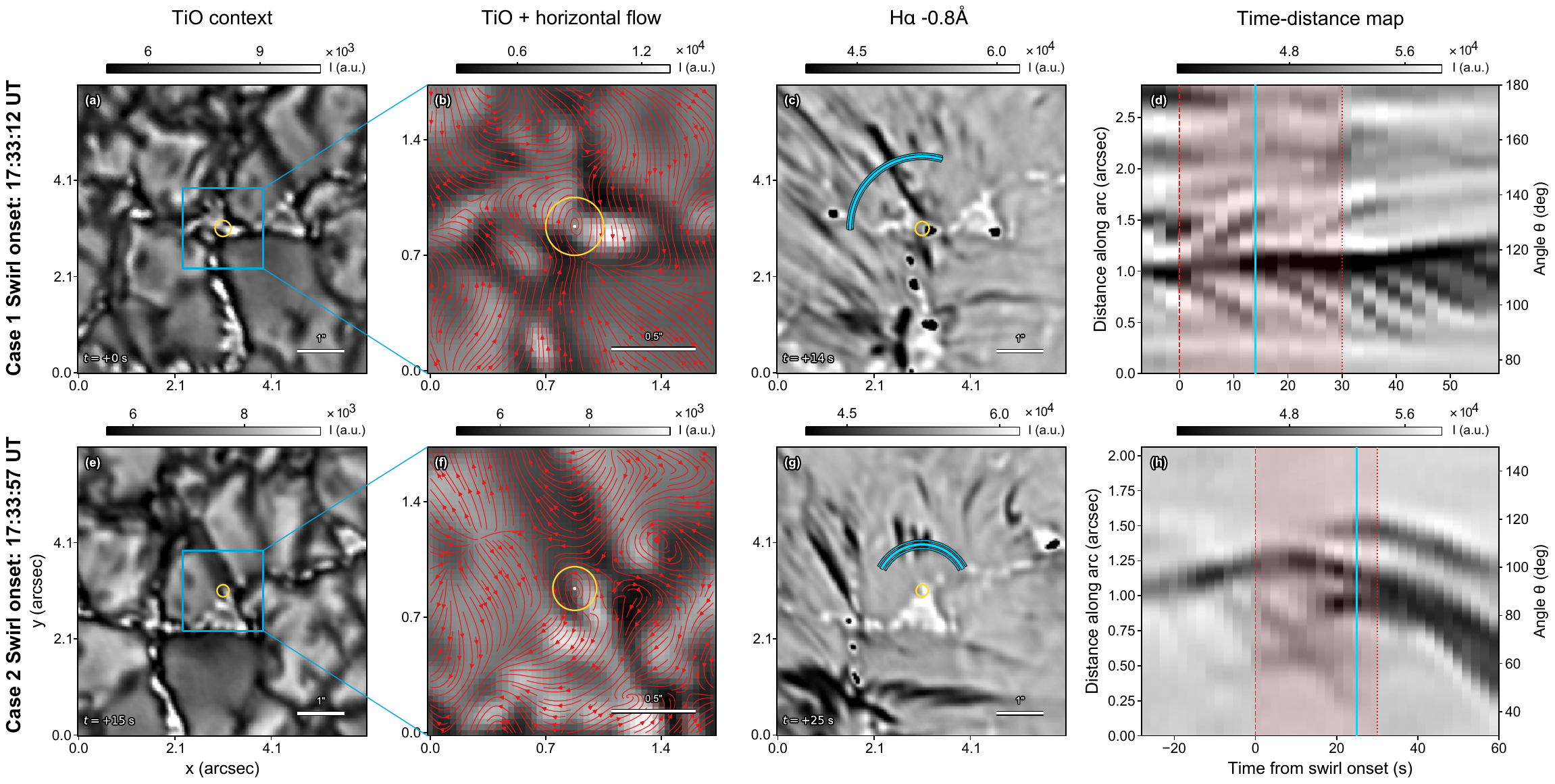}
	\caption{Two representative Class II events. The upper and lower rows show Cases 1 and 2, respectively. Panels (a) and (e) present the TiO context images, with the cyan boxes indicating the fields of view enlarged in panels (b) and (f). The red streamlines in panels (b) and (f) show the photospheric horizontal velocity fields derived using SUVEL. Yellow circles mark the positions and characteristic sizes of the detected swirls. Panels (c) and (g) show the corresponding H$\alpha$ $-0.8$~\AA\ images at $\Delta t=+14$ s and $+25$ s, respectively, where $\Delta t=0$ denotes the swirl onset time. The cyan arcs indicate the slits used to construct the time--distance maps in panels (d) and (h). Distance along the slit is shown on the left axis, with the corresponding azimuthal angle on the right axis. The azimuthal angle $\theta$ is measured from the positive image-$x$ direction (to the right) and increases counterclockwise toward the positive image-$y$ direction (upward). The cyan vertical lines mark the times of the H$\alpha$ snapshots shown in panels (c) and (g). The red shaded intervals indicate the lifetimes of swirls. The inclined dark features in the time--distance diagrams indicate apparent lateral motions of the H$\alpha$ structures along the arc-shaped slits. A 3-s animation (Movie~2) shows the evolution of these panels from $-7$ to $+59$ s relative to swirl onset, illustrating apparent lateral motions of pre-existing dark structures during the swirl lifetimes.}
	\label{fig:4}
\end{figure*}

Figure \ref{fig:4} presents two representative Class II events. In both cases, the photospheric swirls are detected in intergranular lanes and are spatially associated with photospheric bright points. The horizontal velocity fields in panels (b) and (f) show clear vortex-like patterns around the detected swirl centers. Unlike the Class I events, the corresponding H$\alpha$ blue-wing features are already present before the detected onset of the photospheric swirls. Nevertheless, during the swirl lifetimes, these features exhibit apparent lateral displacements. The time–distance maps in panels (d) and (h), constructed along the arc-shaped slits shown in panels (c) and (g), reveal such lateral motions along the azimuthal direction, temporally overlapping with the detected photospheric swirls.

These signatures are consistent with rotational or torsional motions of the chromospheric structures, although alternative interpretations, such as transverse swaying or changes in the visibility of unresolved threads, cannot be excluded. Confirming the rotational motion may require spectroscopic measurements of the line-of-sight velocity \citep[e.g.,][]{Sekse2013,DePontieu2014PrevalenceSmallscale}, which are not available for the present dataset. If the observed motions are indeed triggered or modulated by photospheric swirls, their temporal correspondence with the swirls would be consistent with an upward transfer of angular momentum from photospheric vortical motions to the overlying chromosphere, potentially mediated by upward-propagating transverse perturbations \citep[e.g.,][]{Liu2019NC}.

\section{Monte Carlo Experiments}\label{sec:MC}

The 32 associated events identified above correspond to an observed association rate of 10.7\%. Given the prevalence of both photospheric swirls and chromospheric spicules, some of these associations may occur by coincidence. We therefore performed Monte Carlo experiments to estimate the expected chance-association rate, while accounting for the preference of photospheric swirls for intergranular lanes.

The 300 observed swirls examined in Section \ref{sec:res} were used as templates. For each artificial event, we retained the observed onset time, lifetime, and frame-dependent radius, but randomly reassigned its center within the valid FOV; the assigned position remained fixed throughout the event. To account for the spatial preference shown in Figure \ref{fig:1}(d), the number of frames in which each artificial swirl was located close to an intergranular lane was constrained to match that of its observed template. The randomized population therefore preserves the temporal, size, and intergranular-lane-selection properties of the observed swirls while removing their original spatial correspondence with the chromospheric structures.

We performed five independent trials, each containing 300 artificial swirls, and visually inspected the corresponding TiO and H$\alpha$ time-series movies for spicule associations. The five trials yielded 17, 14, 11, 13, and 15 matches, respectively (see Figure \ref{fig:2}(b)). 
This corresponds to a pooled chance-association rate of \(70/1500=4.67\%\) (Wilson 95\% confidence interval: 3.71\%--5.85\%) and an average of \(14.0\pm2.24\) matches per trial. In comparison, 32 of the 300 observed swirls (\(10.67\%\)) were associated with spicules, a rate 2.29 times the random expectation. Under a pooled binomial null model with a chance-association probability of 4.67\%, the one-sided probability of obtaining at least 32 associations among 300 events is \(p=1.46\times10^{-5}\). These results indicate that the observed excess of swirl--spicule associations is unlikely to be explained solely by coincidence, even after accounting for the preference of photospheric swirls for intergranular lanes.

\section{Discussion and Conclusion}\label{sec:diss}

\subsection{Observational Limitations}

The spatial associations and the temporal ordering identified in the Class I events are consistent with photospheric vortical motions contributing to spicule formation or enhancement, as suggested by analytical and numerical studies \citep{Shibata1985,Kitiashvili2013,Gong2026FormationDynamics}. However, these observations do not uniquely establish causality: both phenomena could respond to a common underlying process, such as small-scale magnetic-field evolution. Vortical motions and magnetic reconnection may also act together. For example, \citet{Gong2026FormationDynamics} found that a photospheric vortex twists the magnetic field and develops upward, with the resulting spicule-like event driven jointly by the vortical motion and the induced reconnection.

Distinguishing among these possibilities requires magnetic-field measurements with sufficient spatial and temporal resolution. Many of the swirls and associated spicules are found near photospheric bright points and network regions, suggesting a potential magnetic origin of spicules \citep{Yurchyshyn2013,Samanta2019}. During the observations analyzed here, the Near Infra-Red Imaging Spectropolarimeter (NIRIS; \citealp{Cao2012NIRIS}) at GST obtained full spectropolarimetric measurements of the Fe~I 1.56~$\mu$m line. We applied the weak-field approximation to estimate the line-of-sight magnetic field. However, the 42-s cadence of the NIRIS observations is longer than the lifetimes of a substantial fraction of the detected swirls and spicules, while the inferred magnetic field also suffers from a relatively low signal-to-noise ratio. Consequently, these measurements cannot establish the causal relationship between photospheric vortical motions, magnetic-field evolution, and the chromospheric response in individual events.

The spatial and temporal correspondence is also subject to observational uncertainties. The precise footpoint locations of the spicules cannot be unambiguously determined from the H$\alpha$ $-0.8$~\AA\ images because of their complex and rapidly evolving morphology, line-of-sight superposition, opacity effects, and the height-dependent displacement of inclined magnetic structures. These effects introduce uncertainties into the spatial correspondence between the photospheric swirls and chromospheric spicules. In addition, the inferred onset times of the swirls are limited by the 15-s cadence of the TiO observations and by the detection thresholds of SUVEL and ASDA. Weak vortex-like flows may already be present before a swirl formally satisfies the ASDA detection criteria, as illustrated by the Class I examples in Figure \ref{fig:3}. The ASDA-defined onset time may therefore be regarded as an observational estimate rather than the exact physical onset of the vortical motion.

For the Class II events, the apparent rotational motions of spicules are not uniquely attributable to the transfer of rotational motions from the photosphere. Rotational or torsional motions may also be generated by magnetic reconnection \citep{Danilovic2023,Dong2026}, similar to the mini-filament eruption model for coronal jets \citep{Sterling2015,Wyper2017UniversalModel}. Such reconnection could itself be facilitated by magnetic stress and free energy injected by photospheric vortical motions \citep[e.g.,][]{Pariat2009MODELSOLAR,Gong2026FormationDynamics}, providing an indirect contribution from swirls rather than direct upward transfer of rotational motions or angular momentum. The present observations cannot distinguish these pathways. Moreover, other processes, including transverse kink motions \citep[e.g.,][]{Goossens2014TRANSVERSEROTATIONAL,Shetye2021NatureHighfrequency} and baroclinic effects \citep{Dey2026}, may also contribute to the apparent rotational signatures.

\subsection{Interpretation of the Low Association Rate}

Because our sample is selected from detected photospheric swirls, the reported association rate describes the fraction of swirls with identifiable spicule counterparts. It does not determine the fraction of spicules with or without associated swirls, which would require an independently selected spicule sample. Reliable identification and counting of individual spicules are hindered by their overlap and rapid evolution in the present observations.

If we assume the currently identified swirl--spicule associations are all valid and convincing, the relatively low observed association rate of 10.7\% remains to be explained. Several observational and physical factors may contribute to this result.

First, the detected swirl population is limited by the temporal resolution. The cadence of the TiO observations is 15~s, and our requirement that valid swirls persist for at least 30~s excludes shorter-lived events. Higher-cadence observations have revealed a substantial population of photospheric swirls with shorter lifetimes \citep[e.g.,][]{Liu2019NC}. The swirls identified in the present study therefore represent only a subset of the underlying swirl population. Consequently, short-lived swirls that may be associated with spicules could remain undetected.

Second, line-of-sight superposition in the H$\alpha$ images may obscure some genuine associations. Some photospheric swirls are located beneath regions containing dense clusters of spicules. In such regions, a newly formed or enhanced spicule associated with an underlying swirl may be obscured by, or blended with, pre-existing fibrillar structures, making its temporal and spatial association with the photospheric swirl difficult to establish unambiguously.

Third, the relatively low association rate may have a physical origin: perhaps not all photospheric swirls are capable of producing a detectable chromospheric response. The formation or modulation of spicules may require the swirls to satisfy certain conditions related to their lifetime, velocity, size, or the local magnetic field configuration. The present sample is insufficient to identify which properties, if any, distinguish spicule-associated swirls from the remaining swirl population. Future studies combining larger observational samples with high-cadence spectropolarimetric measurements could test for systematic differences between these populations. Numerical simulations could be used to further explore the relevant parameter space and determine the conditions under which photospheric vortical motions can produce upward flows or spicule-like structures.

\subsection{Conclusion}

In this Letter, we investigate the relationship between spicules and photospheric swirls using high-resolution observations of the photosphere and chromosphere. Among the 300 swirls examined, 32 events (10.7\%) show potential associations with spicules. In 23 Class I events, a spicule appears or becomes enhanced concurrently with or shortly after the detection of a swirl, whereas in the remaining nine Class II events, pre-existing spicules exhibit apparent lateral or rotational motions during the swirl lifetime. In all 32 events, the apparent footpoint regions of the H$\alpha$ blue-wing spicules are located close to the detected photospheric swirls. Monte Carlo experiments further show that the observed association rate is significantly higher than that expected by chance, even after accounting for the preference of photospheric swirls for intergranular lanes.

To our knowledge, this work represents one of the first statistical observational investigations of the proposed connection between photospheric swirls and chromospheric spicules \citep{Shibata1985,Kitiashvili2013,Oxley2020,Scalisi2023}. Our results support the existence of a physical coupling between photospheric vortical motions and at least a subset of spicules, potentially involving both the formation or enhancement of spicules and the modulation of pre-existing spicular structures. If such coupling facilitates the upward transfer of energy and angular momentum, it may provide a pathway through which small-scale photospheric vortical motions impact the upper solar atmosphere. Given the potential role of spicules in supplying mass and energy to the corona and solar wind \citep[e.g.,][]{DePontieu2007,Tian2014,Samanta2019,Skirvin2024ModellingConnection,Dey2026,Ni2026EnergyMass}, understanding this coupling may therefore have broader implications for the transport of mass and energy through the solar atmosphere.

However, considering the limitation in current observations, further research is required to determine the physical nature and prevalence of this coupling. In particular, high-resolution spectropolarimetric observations with sufficient temporal resolution are needed to simultaneously measure chromospheric Doppler velocities and photospheric magnetic-field evolution. Additionally, state-of-the-art radiative MHD simulations will also be essential for identifying the relevant energy- and momentum-transfer processes, determining the physical conditions under which photospheric vortices produce observable spicular responses, and enabling direct statistical comparisons with observations.

\begin{acknowledgments}
	
This work is supported by the National Natural Science Foundation of China (grant No. 12425301) and the Strategic Priority Research Program of the Chinese Academy of Science (grant No. XDB0560000).
H.T. also acknowledges support from the New Cornerstone Science Foundation through the Xplorer Prize.
Furthermore,
T.V.D received financial support from the Flemish Government under the long-term structural Methusalem
funding program, project SOUL: Stellar evolution in
full glory, grant METH/24/012 at KU Leuven. The research that led to these results was subsidized by the
Belgian Federal Science Policy Office through the contract B2/223/P1/CLOSE-UP. It is also part of the DynaSun project and has thus received funding under the
Horizon Europe program of the European Union under
grant agreement (No. 101131534). Views and opinions
expressed are however those of the author(s) only and do
not necessarily reflect those of the European Union and
therefore the European Union cannot be held responsible for them. 
RE is grateful to the Science and Technology Facilities Council (STFC, grant No.~ST/M000826/1), UK. 
R.E. also acknowledges NKFIH (OTKA, grant No.~K142987 and Excellence Grant, grant No.~TKP2021-NKTA-64), Hungary, and PIFI (China, grant No.~2024PVA0043) for enabling this research. 
We gratefully acknowledge the use of data from the Goode Solar Telescope (GST) of the Big Bear Solar Observatory (BBSO). BBSO operation is supported by US NSF AGS-2309939 grant and New Jersey Institute of Technology. GST operation is partly supported by the Korea Astronomy and Space Science Institute and the Seoul National University. We are also grateful for discussions with the members of the ISSI and ISSI-BJ team "Small-scale Eruptions on the Sun".

\end{acknowledgments}
%

\vspace{5mm}
\facilities{BBSO/GST, SDO/AIA}


\software{SUVEL \citep{Liu2025}, ASDA \citep{Liu2019ASDA,Xie2025method}, SunPy \citep{SunPy2020}}




\bibliography{sample631}{}

@ARTICLE{Oxley2020,
       author = {{Oxley}, William and {Scalisi}, Joseph and {Ruderman}, Michael S. and {Erd{\'e}lyi}, R{\'o}bert},
        title = "{Formation of Chromospheric Spicules in Magnetic Bright Points: An Analytical Approach Using Cartesian Slab Geometry}",
      journal = {\apj},
         year = 2020,
        month = dec,
       volume = {905},
       number = {2},
          eid = {168},
        pages = {168},
          doi = {10.3847/1538-4357/abcafe},
       adsurl = {https://ui.adsabs.harvard.edu/abs/2020ApJ...905..168O}
}

@ARTICLE{Zaqarashvili2009,
       author = {{Zaqarashvili}, T.~V. and {Erd{\'e}lyi}, R.},
        title = "{Oscillations and Waves in Solar Spicules}",
      journal = {\ssr},
         year = 2009,
        month = dec,
       volume = {149},
       number = {1-4},
        pages = {355-388},
          doi = {10.1007/s11214-009-9549-y},
archivePrefix = {arXiv},
       eprint = {0906.1783},
 primaryClass = {astro-ph.SR},
       adsurl = {https://ui.adsabs.harvard.edu/abs/2009SSRv..149..355Z}
}

@ARTICLE{Bate2022,
       author = {{Bate}, W. and {Jess}, D.~B. and {Nakariakov}, V.~M. and {Grant}, S.~D.~T. and {Jafarzadeh}, S. and {Stangalini}, M. and {Keys}, P.~H. and {Christian}, D.~J. and {Keenan}, F.~P.},
        title = "{High-frequency Waves in Chromospheric Spicules}",
      journal = {\apj},
         year = 2022,
        month = may,
       volume = {930},
       number = {2},
          eid = {129},
        pages = {129},
          doi = {10.3847/1538-4357/ac5c53},
archivePrefix = {arXiv},
       eprint = {2203.04997},
 primaryClass = {astro-ph.SR},
       adsurl = {https://ui.adsabs.harvard.edu/abs/2022ApJ...930..129B}
}

@article{Lemen2012,
	author = {Lemen, J. R. and Title, A. M. and Akin, D. J. and Boerner, P. F. and Chou, C. and Drake, J. F. and Duncan, D. W. and Edwards, C. G. and Friedlaender, F. M. and Heyman, G. F. and Hurlburt, N. E. and Katz, N. L. and Kushner, G. D. and Levay, M. and Lindgren, R. W. and Mathur, D. P. and McFeaters, E. L. and Mitchell, S. and Rehse, R. A. and Schrijver, C. J. and Springer, L. A. and Stern, R. A. and Tarbell, T. D. and Wuelser, J.-P. and Wolfson, C. J. and Yanari, C. and Bookbinder, J. A. and Cheimets, P. N. and Caldwell, D. and Deluca, E. E. and Gates, R. and Golub, L. and Park, S. and Podgorski, W. A. and Bush, R. I. and Scherrer, P. H. and Gummin, M. A. and Smith, P. and Auker, G. and Jerram, P. and Pool, P. and Soufli, R. and Windt, D. L. and Beardsley, S. and Clapp, M. and Lang, J. and Waltham, N.},
	title = {The {{Atmospheric Imaging Assembly}} ({{AIA}}) on the {{Solar Dynamics Observatory}} ({{SDO}})},
	journal = {\solphys},
	year = 2012,
	month = jan,
	volume = {275},
	number = {1-2},
	pages = {17--40},
	doi = {10.1007/s11207-011-9776-8}
}

@ARTICLE{Diaz-Castillo2024,
       author = {{D{\'\i}az-Castillo}, S.~M. and {Fischer}, C.~E. and {Rezaei}, R. and {Steiner}, O. and {Berdyugina}, S.},
        title = "{Connectivity between the solar photosphere and chromosphere in a vortical structure: Observations of multi-phase, small-scale magnetic field amplification}",
      journal = {\aap},
         year = 2024,
        month = nov,
       volume = {691},
          eid = {A37},
        pages = {A37},
          doi = {10.1051/0004-6361/202349081},
archivePrefix = {arXiv},
       eprint = {2409.05769},
 primaryClass = {astro-ph.SR},
       adsurl = {https://ui.adsabs.harvard.edu/abs/2024A&A...691A..37D}
}

@ARTICLE{Crockett2010,
       author = {{Crockett}, P.~J. and {Mathioudakis}, M. and {Jess}, D.~B. and {Shelyag}, S. and {Keenan}, F.~P. and {Christian}, D.~J.},
        title = "{The Area Distribution of Solar Magnetic Bright Points}",
      journal = {\apjl},
         year = 2010,
        month = oct,
       volume = {722},
       number = {2},
        pages = {L188-L193},
          doi = {10.1088/2041-8205/722/2/L188},
archivePrefix = {arXiv},
       eprint = {1009.2410},
 primaryClass = {astro-ph.SR},
       adsurl = {https://ui.adsabs.harvard.edu/abs/2010ApJ...722L.188C}
}

@ARTICLE{Liu2025,
       author = {{Liu}, Jiajia and {Xie}, Quan and {Zhong}, Cheng and {Ye}, Yudong and {Wang}, Yimin and {Ji}, Kaifan and {Wang}, Yuming},
        title = "{Tracking the photospheric horizontal velocity field with shallow U-net models}",
      journal = {\aap},
         year = 2025,
        month = jun,
       volume = {698},
          eid = {A263},
        pages = {A263},
          doi = {10.1051/0004-6361/202453627},
       adsurl = {https://ui.adsabs.harvard.edu/abs/2025A&A...698A.263L}
}

@ARTICLE{Xie2026,
       author = {{Xie}, Quan and {Liu}, Jiajia and {Erd{\'e}lyi}, Robert and {Wang}, Yuming},
        title = "{Inferring Photospheric Horizontal Flows from Multiple Observations with SUVEL Models}",
      journal = {\apj},
         year = 2026,
        month = feb,
       volume = {998},
       number = {2},
          eid = {334},
        pages = {334},
          doi = {10.3847/1538-4357/ae3ddf},
archivePrefix = {arXiv},
       eprint = {2601.18183},
 primaryClass = {astro-ph.SR},
       adsurl = {https://ui.adsabs.harvard.edu/abs/2026ApJ...998..334X}
}

@ARTICLE{Xie2025method,
       author = {{Xie}, Quan and {Liu}, Jiajia and {Erd{\'e}lyi}, Robert and {Wang}, Yuming},
        title = "{Improving the {\ensuremath{\Gamma}}-functions method for vortex identification}",
      journal = {\aap},
         year = 2025,
        month = aug,
       volume = {700},
          eid = {A6},
        pages = {A6},
          doi = {10.1051/0004-6361/202554524},
archivePrefix = {arXiv},
       eprint = {2505.14384},
 primaryClass = {astro-ph.SR},
       adsurl = {https://ui.adsabs.harvard.edu/abs/2025A&A...700A...6X}
}

@ARTICLE{Turkay2026,
       author = {{Turkay}, Shivdev Singh and {Scullion}, Eamon and {Botha}, Gert J.~J. and {Rees-Crockford}, Thomas},
        title = "{The Reliability of Local Correlation Tracking for Inferring Photospheric Intensity Vortices}",
      journal = {\apj},
         year = 2026,
        month = mar,
       volume = {999},
       number = {1},
          eid = {58},
        pages = {58},
          doi = {10.3847/1538-4357/ae3dd3},
       adsurl = {https://ui.adsabs.harvard.edu/abs/2026ApJ...999...58T}
}

@ARTICLE{Pesnell2012,
	author = {{Pesnell}, W. Dean and {Thompson}, B.~J. and {Chamberlin}, P.~C.},
	title = "{The Solar Dynamics Observatory (SDO)}",
	journal = {\solphys},
	year = 2012,
	month = jan,
	volume = {275},
	number = {1-2},
	pages = {3-15},
	doi = {10.1007/s11207-011-9841-3},
	adsurl = {https://ui.adsabs.harvard.edu/abs/2012SoPh..275....3P}
}

@ARTICLE{McClure2026,
	author = {{McClure}, Lauren and {Silva}, Suzana and {Verth}, Gary and {Ballai}, Istvan and {Fedun}, Viktor},
	title = "{Collective Vortex Dynamics: From Isolated Vortices to Their Communities}",
	journal = {\apj},
	year = 2026,
	month = nov,
	volume = {1011},
	number = {1},
	eid = {111},
	pages = {111},
	doi = {10.3847/1538-4357/aeb1a6},
	archivePrefix = {arXiv},
	eprint = {2603.04285},
	primaryClass = {astro-ph.SR},
	adsurl = {https://ui.adsabs.harvard.edu/abs/2026ApJ..1011..111M}
}

@ARTICLE{Xie2025observation,
       author = {{Xie}, Quan and {Liu}, Jiajia and {Nelson}, Chris J. and {Erd{\'e}lyi}, Robert and {Wang}, Yuming},
        title = "{Photospheric Swirls in a Quiet-Sun Region}",
      journal = {\apj},
         year = 2025,
        month = jan,
       volume = {979},
       number = {1},
          eid = {27},
        pages = {27},
          doi = {10.3847/1538-4357/ad99d4},
archivePrefix = {arXiv},
       eprint = {2412.03816},
 primaryClass = {astro-ph.SR},
       adsurl = {https://ui.adsabs.harvard.edu/abs/2025ApJ...979...27X}
}

@ARTICLE{Qi2025,
       author = {{Qi}, Youqian and {Huang}, Zhenghua and {Xia}, Lidong and {Fu}, Hui and {Liu}, Jiajia and {Xie}, Quan and {Bi}, Yi and {Guo}, Mingzhe},
        title = "{Dynamics of granules and intergranular lanes at the base of H{\ensuremath{\alpha}} jets}",
      journal = {\aap},
         year = 2025,
        month = nov,
       volume = {703},
          eid = {A281},
        pages = {A281},
          doi = {10.1051/0004-6361/202556245},
       adsurl = {https://ui.adsabs.harvard.edu/abs/2025A&A...703A.281Q}
}

@ARTICLE{DePontieu2004,
       author = {{De Pontieu}, Bart and {Erd{\'e}lyi}, Robert and {James}, Stewart P.},
        title = "{Solar chromospheric spicules from the leakage of photospheric oscillations and flows}",
      journal = {\nat},
         year = 2004,
        month = jul,
       volume = {430},
       number = {6999},
        pages = {536-539},
          doi = {10.1038/nature02749},
       adsurl = {https://ui.adsabs.harvard.edu/abs/2004Natur.430..536D}
}

@ARTICLE{DePontieu2011,
       author = {{De Pontieu}, B. and {McIntosh}, S.~W. and {Carlsson}, M. and {Hansteen}, V.~H. and {Tarbell}, T.~D. and {Boerner}, P. and {Martinez-Sykora}, J. and {Schrijver}, C.~J. and {Title}, A.~M.},
        title = "{The Origins of Hot Plasma in the Solar Corona}",
      journal = {Science},
         year = 2011,
        month = jan,
       volume = {331},
       number = {6013},
        pages = {55},
          doi = {10.1126/science.1197738},
       adsurl = {https://ui.adsabs.harvard.edu/abs/2011Sci...331...55D}
}

@ARTICLE{Tsiropoula2012,
       author = {{Tsiropoula}, G. and {Tziotziou}, K. and {Kontogiannis}, I. and {Madjarska}, M.~S. and {Doyle}, J.~G. and {Suematsu}, Y.},
        title = "{Solar Fine-Scale Structures. I. Spicules and Other Small-Scale, Jet-Like Events at the Chromospheric Level: Observations and Physical Parameters}",
      journal = {\ssr},
         year = 2012,
        month = sep,
       volume = {169},
       number = {1-4},
        pages = {181-244},
          doi = {10.1007/s11214-012-9920-2},
archivePrefix = {arXiv},
       eprint = {1207.3956},
 primaryClass = {astro-ph.SR},
       adsurl = {https://ui.adsabs.harvard.edu/abs/2012SSRv..169..181T}
}

@ARTICLE{DePontieu2007,
       author = {{De Pontieu}, B. and {McIntosh}, S.~W. and {Carlsson}, M. and {Hansteen}, V.~H. and {Tarbell}, T.~D. and {Schrijver}, C.~J. and {Title}, A.~M. and {Shine}, R.~A. and {Tsuneta}, S. and {Katsukawa}, Y. and {Ichimoto}, K. and {Suematsu}, Y. and {Shimizu}, T. and {Nagata}, S.},
        title = "{Chromospheric Alfv{\'e}nic Waves Strong Enough to Power the Solar Wind}",
      journal = {Science},
         year = 2007,
        month = dec,
       volume = {318},
       number = {5856},
        pages = {1574},
          doi = {10.1126/science.1151747},
       adsurl = {https://ui.adsabs.harvard.edu/abs/2007Sci...318.1574D}
}

@ARTICLE{Samanta2019,
       author = {{Samanta}, Tanmoy and {Tian}, Hui and {Yurchyshyn}, Vasyl and {Peter}, Hardi and {Cao}, Wenda and {Sterling}, Alphonse and {Erd{\'e}lyi}, Robertus and {Ahn}, Kwangsu and {Feng}, Song and {Utz}, Dominik and {Banerjee}, Dipankar and {Chen}, Yajie},
        title = "{Generation of solar spicules and subsequent atmospheric heating}",
      journal = {Science},
         year = 2019,
        month = nov,
       volume = {366},
       number = {6467},
        pages = {890-894},
          doi = {10.1126/science.aaw2796},
archivePrefix = {arXiv},
       eprint = {2006.02571},
 primaryClass = {astro-ph.SR},
       adsurl = {https://ui.adsabs.harvard.edu/abs/2019Sci...366..890S}
}

@ARTICLE{Bose2025,
       author = {{Bose}, Souvik and {Joshi}, Jayant and {Testa}, Paola and {De Pontieu}, Bart},
        title = "{On the Million-degree Signature of Spicules}",
      journal = {\apjl},
         year = 2025,
        month = apr,
       volume = {983},
       number = {1},
          eid = {L7},
        pages = {L7},
          doi = {10.3847/2041-8213/adc30d},
archivePrefix = {arXiv},
       eprint = {2503.08887},
 primaryClass = {astro-ph.SR},
       adsurl = {https://ui.adsabs.harvard.edu/abs/2025ApJ...983L...7B}
}

@ARTICLE{Tian2014,
       author = {{Tian}, H. and {DeLuca}, E.~E. and {Cranmer}, S.~R. and {De Pontieu}, B. and {Peter}, H. and {Mart{\'\i}nez-Sykora}, J. and {Golub}, L. and {McKillop}, S. and {Reeves}, K.~K. and {Miralles}, M.~P. and {McCauley}, P. and {Saar}, S. and {Testa}, P. and {Weber}, M. and {Murphy}, N. and {Lemen}, J. and {Title}, A. and {Boerner}, P. and {Hurlburt}, N. and {Tarbell}, T.~D. and {Wuelser}, J.~P. and {Kleint}, L. and {Kankelborg}, C. and {Jaeggli}, S. and {Carlsson}, M. and {Hansteen}, V. and {McIntosh}, S.~W.},
        title = "{Prevalence of small-scale jets from the networks of the solar transition region and chromosphere}",
      journal = {Science},
         year = 2014,
        month = oct,
       volume = {346},
       number = {6207},
          eid = {1255711},
        pages = {1255711},
          doi = {10.1126/science.1255711},
archivePrefix = {arXiv},
       eprint = {1410.6143},
 primaryClass = {astro-ph.SR},
       adsurl = {https://ui.adsabs.harvard.edu/abs/2014Sci...346A.315T}
}

@ARTICLE{RvdV2009,
       author = {{Rouppe van der Voort}, L. and {Leenaarts}, J. and {de Pontieu}, B. and {Carlsson}, M. and {Vissers}, G.},
        title = "{On-disk Counterparts of Type II Spicules in the Ca II 854.2 nm and H{\ensuremath{\alpha}} Lines}",
      journal = {\apj},
         year = 2009,
        month = nov,
       volume = {705},
       number = {1},
        pages = {272-284},
          doi = {10.1088/0004-637X/705/1/272},
archivePrefix = {arXiv},
       eprint = {0909.2115},
 primaryClass = {astro-ph.SR},
       adsurl = {https://ui.adsabs.harvard.edu/abs/2009ApJ...705..272R}
}

@ARTICLE{Dey2022,
       author = {{Dey}, Sahel and {Chatterjee}, Piyali and {O.~V.~S.~N.}, Murthy and {Kors{\'o}s}, Marianna B. and {Liu}, Jiajia and {Nelson}, Christopher J. and {Erd{\'e}lyi}, Robertus},
        title = "{Polymeric jets throw light on the origin and nature of the forest of solar spicules}",
      journal = {Nature Physics},
         year = 2022,
        month = mar,
       volume = {18},
       number = {5},
        pages = {595-600},
          doi = {10.1038/s41567-022-01522-1},
archivePrefix = {arXiv},
       eprint = {2211.04493},
 primaryClass = {astro-ph.SR},
       adsurl = {https://ui.adsabs.harvard.edu/abs/2022NatPh..18..595D}
}

@ARTICLE{Iijima2017,
       author = {{Iijima}, H. and {Yokoyama}, T.},
        title = "{A Three-dimensional Magnetohydrodynamic Simulation of the Formation of Solar Chromospheric Jets with Twisted Magnetic Field Lines}",
      journal = {\apj},
         year = 2017,
        month = oct,
       volume = {848},
       number = {1},
          eid = {38},
        pages = {38},
          doi = {10.3847/1538-4357/aa8ad1},
archivePrefix = {arXiv},
       eprint = {1709.01522},
 primaryClass = {astro-ph.SR},
       adsurl = {https://ui.adsabs.harvard.edu/abs/2017ApJ...848...38I}
}

@ARTICLE{Sykora2017,
       author = {{Mart{\'\i}nez-Sykora}, J. and {De Pontieu}, B. and {Hansteen}, V.~H. and {Rouppe van der Voort}, L. and {Carlsson}, M. and {Pereira}, T.~M.~D.},
        title = "{On the generation of solar spicules and Alfv{\'e}nic waves}",
      journal = {Science},
         year = 2017,
        month = jun,
       volume = {356},
       number = {6344},
        pages = {1269-1272},
          doi = {10.1126/science.aah5412},
archivePrefix = {arXiv},
       eprint = {1710.07559},
 primaryClass = {astro-ph.SR},
       adsurl = {https://ui.adsabs.harvard.edu/abs/2017Sci...356.1269M}
}

@ARTICLE{Yurchyshyn2013,
       author = {{Yurchyshyn}, V. and {Abramenko}, V. and {Goode}, P.},
        title = "{Dynamics of Chromospheric Upflows and Underlying Magnetic Fields}",
      journal = {\apj},
         year = 2013,
        month = apr,
       volume = {767},
       number = {1},
          eid = {17},
        pages = {17},
          doi = {10.1088/0004-637X/767/1/17},
archivePrefix = {arXiv},
       eprint = {1303.4766},
 primaryClass = {astro-ph.SR},
       adsurl = {https://ui.adsabs.harvard.edu/abs/2013ApJ...767...17Y}
}

@ARTICLE{Tziotziou2023,
       author = {{Tziotziou}, K. and {Scullion}, E. and {Shelyag}, S. and {Steiner}, O. and {Khomenko}, E. and {Tsiropoula}, G. and {Canivete Cuissa}, J.~R. and {Wedemeyer}, S. and {Kontogiannis}, I. and {Yadav}, N. and {Kitiashvili}, I.~N. and {Skirvin}, S.~J. and {Dakanalis}, I. and {Kosovichev}, A.~G. and {Fedun}, V.},
        title = "{Vortex Motions in the Solar Atmosphere}",
      journal = {\ssr},
         year = 2023,
        month = feb,
       volume = {219},
       number = {1},
          eid = {1},
        pages = {1},
          doi = {10.1007/s11214-022-00946-8},
       adsurl = {https://ui.adsabs.harvard.edu/abs/2023SSRv..219....1T}
}

@ARTICLE{Cao2010,
       author = {{Cao}, W. and {Gorceix}, N. and {Coulter}, R. and {Ahn}, K. and {Rimmele}, T.~R. and {Goode}, P.~R.},
        title = "{Scientific instrumentation for the 1.6 m New Solar Telescope in Big Bear}",
      journal = {Astronomische Nachrichten},
         year = 2010,
        month = jun,
       volume = {331},
       number = {6},
        pages = {636},
          doi = {10.1002/asna.201011390},
       adsurl = {https://ui.adsabs.harvard.edu/abs/2010AN....331..636C}
}

@INPROCEEDINGS{Cao2012NIRIS,
       author = {{Cao}, W. and {Goode}, P.~R. and {Ahn}, K. and {Gorceix}, N. and {Schmidt}, W. and {Lin}, H.},
        title = "{NIRIS: The Second Generation Near-Infrared Imaging Spectro-polarimeter for the 1.6 Meter New Solar Telescope}",
    booktitle = {Second ATST-EAST Meeting: Magnetic Fields from the Photosphere to the Corona.},
         year = 2012,
       editor = {{Rimmele}, T.~R. and {Tritschler}, A. and {W{\"o}ger}, F. and {Collados Vera}, M. and {Socas-Navarro}, H. and {Schlichenmaier}, R. and {Carlsson}, M. and {Berger}, T. and {Cadavid}, A. and {Gilbert}, P.~R. and {Goode}, P.~R. and {Kn{\"o}lker}, M.},
       series = {Astronomical Society of the Pacific Conference Series},
       volume = {463},
        month = dec,
        pages = {291},
       adsurl = {https://ui.adsabs.harvard.edu/abs/2012ASPC..463..291C}
}

@ARTICLE{Kitiashvili2013,
       author = {{Kitiashvili}, I.~N. and {Kosovichev}, A.~G. and {Lele}, S.~K. and {Mansour}, N.~N. and {Wray}, A.~A.},
        title = "{Ubiquitous Solar Eruptions Driven by Magnetized Vortex Tubes}",
      journal = {\apj},
         year = 2013,
        month = jun,
       volume = {770},
       number = {1},
          eid = {37},
        pages = {37},
          doi = {10.1088/0004-637X/770/1/37},
archivePrefix = {arXiv},
       eprint = {1301.0018},
 primaryClass = {astro-ph.SR},
       adsurl = {https://ui.adsabs.harvard.edu/abs/2013ApJ...770...37K}
}

@ARTICLE{Jess2009,
       author = {{Jess}, David B. and {Mathioudakis}, Mihalis and {Erd{\'e}lyi}, Robert and {Crockett}, Philip J. and {Keenan}, Francis P. and {Christian}, Damian J.},
        title = "{Alfv{\'e}n Waves in the Lower Solar Atmosphere}",
      journal = {Science},
         year = 2009,
        month = mar,
       volume = {323},
       number = {5921},
        pages = {1582},
          doi = {10.1126/science.1168680},
archivePrefix = {arXiv},
       eprint = {0903.3546},
 primaryClass = {astro-ph.SR},
       adsurl = {https://ui.adsabs.harvard.edu/abs/2009Sci...323.1582J}
}

@INPROCEEDINGS{FLCT2008,
       author = {{Fisher}, G.~H. and {Welsch}, B.~T.},
        title = "{FLCT: A Fast, Efficient Method for Performing Local Correlation Tracking}",
    booktitle = {Subsurface and Atmospheric Influences on Solar Activity},
         year = 2008,
       editor = {{Howe}, R. and {Komm}, R.~W. and {Balasubramaniam}, K.~S. and {Petrie}, G.~J.~D.},
       series = {Astronomical Society of the Pacific Conference Series},
       volume = {383},
        month = jan,
    publisher = {ASP},
        pages = {373},
          doi = {10.48550/arXiv.0712.4289},
archivePrefix = {arXiv},
       eprint = {0712.4289},
 primaryClass = {astro-ph},
       adsurl = {https://ui.adsabs.harvard.edu/abs/2008ASPC..383..373F}
}

@ARTICLE{Giagkiozis2018,
       author = {{Giagkiozis}, Ioannis and {Fedun}, Viktor and {Scullion}, Eamon and {Jess}, David B. and {Verth}, Gary},
        title = "{Vortex Flows in the Solar Atmosphere: Automated Identification and Statistical Analysis}",
      journal = {\apj},
         year = 2018,
        month = dec,
       volume = {869},
       number = {2},
          eid = {169},
        pages = {169},
          doi = {10.3847/1538-4357/aaf797},
archivePrefix = {arXiv},
       eprint = {1706.05428},
 primaryClass = {astro-ph.SR},
       adsurl = {https://ui.adsabs.harvard.edu/abs/2018ApJ...869..169G}
}

@ARTICLE{VargasDominguez2011,
       author = {{Vargas Dom{\'\i}nguez}, S. and {Palacios}, J. and {Balmaceda}, L. and {Cabello}, I. and {Domingo}, V.},
        title = "{Spatial distribution and statistical properties of small-scale convective vortex-like motions in a quiet-Sun region}",
      journal = {\mnras},
         year = 2011,
        month = sep,
       volume = {416},
       number = {1},
        pages = {148-154},
          doi = {10.1111/j.1365-2966.2011.19048.x},
archivePrefix = {arXiv},
       eprint = {1105.3092},
 primaryClass = {astro-ph.SR},
       adsurl = {https://ui.adsabs.harvard.edu/abs/2011MNRAS.416..148V}
}

@ARTICLE{LiJin2026,
	author = {{Li}, Jin and {Ni}, Lei and {Erd{\'e}lyi}, Robertus and {Lin}, Jun and {Yan}, Xiaoli and {Cheng}, Guanchong},
	title = "{Radiative MHD Studies of Solar Spicules: Driving Mechanisms and the Role of Background Magnetic Field}",
	journal = {Research in Astronomy and Astrophysics},
	year = 2026,
	month = sep,
	volume = {26},
	number = {9},
	eid = {095015},
	pages = {095015},
	doi = {10.1088/1674-4527/ae616d},
	archivePrefix = {arXiv},
	eprint = {2605.24374},
	primaryClass = {astro-ph.SR},
	adsurl = {https://ui.adsabs.harvard.edu/abs/2026RAA....26i5015L}
}

@ARTICLE{Sekse2013,
       author = {{Sekse}, D.~H. and {Rouppe van der Voort}, L. and {De Pontieu}, B. and {Scullion}, E.},
        title = "{Interplay of Three Kinds of Motion in the Disk Counterpart of Type II Spicules: Upflow, Transversal, and Torsional Motions}",
      journal = {\apj},
         year = 2013,
        month = may,
       volume = {769},
       number = {1},
          eid = {44},
        pages = {44},
          doi = {10.1088/0004-637X/769/1/44},
archivePrefix = {arXiv},
       eprint = {1304.2304},
 primaryClass = {astro-ph.SR},
       adsurl = {https://ui.adsabs.harvard.edu/abs/2013ApJ...769...44S}
}

@article{DePontieu2014PrevalenceSmallscale,
  title = {On the Prevalence of Small-Scale Twist in the Solar Chromosphere and Transition Region},
  author = {De Pontieu, B. and Rouppe Van Der Voort, L. and McIntosh, S. W. and Pereira, T. M. D. and Carlsson, M. and Hansteen, V. and Skogsrud, H. and Lemen, J. and Title, A. and Boerner, P. and Hurlburt, N. and Tarbell, T. D. and Wuelser, J. P. and De Luca, E. E. and Golub, L. and McKillop, S. and Reeves, K. and Saar, S. and Testa, P. and Tian, H. and Kankelborg, C. and Jaeggli, S. and Kleint, L. and {Martinez-Sykora}, J.},
  year = 2014,
  month = oct,
  journal = {Science},
  volume = {346},
  number = {6207},
  pages = {1255732},
  issn = {0036-8075, 1095-9203},
  doi = {10.1126/science.1255732},
  urldate = {2026-09-22}
}

@article{Kuridze2015DYNAMICSRAPID,
  author = {Kuridze, D. and Henriques, V. and Mathioudakis, M. and Erd{\'e}lyi, R. and Zaqarashvili, T. V. and Shelyag, S. and Keys, P. H. and Keenan, F. P.},
  title = {{{THE DYNAMICS OF RAPID REDSHIFTED AND BLUESHIFTED EXCURSIONS IN THE SOLAR H}} {\emph{{$\alpha$}}} {{LINE}}},
  journal = {\apj},
  year = 2015,
  month = mar,
  volume = {802},
  number = {1},
  pages = {26},
  doi = {10.1088/0004-637X/802/1/26}
}

@ARTICLE{Gong2026FormationDynamics,
author = {{Gong}, Liufan and {Ni}, Lei and {Cheng}, Guanchong and {Liu}, Jiajia and {Xie}, Quan and {Erd{\'e}lyi}, Robert},
title = "{Formation dynamics of a rotating solar spicule-like event and associated energy-mass transport}",
journal = {\aap},
year = 2026,
month = nov,
volume = {715},
eid = {A222},
pages = {A222},
doi = {10.1051/0004-6361/202661571},
adsurl = {https://ui.adsabs.harvard.edu/abs/2026A&A...715A.222G}
}

@article{Goossens2014TRANSVERSEROTATIONAL,
  author = {Goossens, M. and Soler, R. and Terradas, J. and Van Doorsselaere, T. and Verth, G.},
  title = {{{THE TRANSVERSE AND ROTATIONAL MOTIONS OF MAGNETOHYDRODYNAMIC KINK WAVES IN THE SOLAR ATMOSPHERE}}},
  journal = {\apj},
  year = 2014,
  month = may,
  volume = {788},
  number = {1},
  pages = {9},
  doi = {10.1088/0004-637X/788/1/9}
}

@article{Skirvin2024ModellingConnection,
  title = {Modelling the Connection between Propagating Disturbances and Solar Spicules},
  author = {Skirvin, S. J. and Samanta, T. and Van Doorsselaere, T.},
  date = {2024-09},
  year = 2024,
  journaltitle = {Astronomy \& Astrophysics},
  shortjournal = {A\&A},
  volume = {689},
  pages = {A135},
  doi = {10.1051/0004-6361/202450186}
}

@ARTICLE{SunPy2020,
  author  = {{The SunPy Community} and others},
  title   = {The SunPy Project: Open Source Development and Status
             of the Version 1.0 Core Package},
  journal = {\apj},
  year    = {2020},
  volume  = {890},
  pages   = {68},
  doi     = {10.3847/1538-4357/ab4f7a}
}

@ARTICLE{Dong2026,
       author = {{Dong}, Qifan and {Yan}, Xiaoli and {Xue}, Zhike and {Yang}, Liheng and {Wang}, Jincheng and {Duan}, Yadan and {Xu}, Zhe and {Zhou}, Yian and {Zhang}, Xinsheng and {Wu}, Zongyin and {Wu}, Guotang},
        title = "{Observational Evidence of Solar Spicules Associated with Microfilament Eruptions Using DKIST}",
      journal = {\apjl},
         year = 2026,
        month = jul,
       volume = {1005},
       number = {2},
          eid = {L60},
        pages = {L60},
          doi = {10.3847/2041-8213/ae80be},
archivePrefix = {arXiv},
       eprint = {2606.17677},
 primaryClass = {astro-ph.SR},
       adsurl = {https://ui.adsabs.harvard.edu/abs/2026ApJ..1005L..60D}
}

@ARTICLE{Dey2026,
       author = {{Dey}, Sahel and {Chatterjee}, Piyali and {Erd{\'e}lyi}, Robertus},
        title = "{Solar Spicule Rotation Driven by Plasma Curtain-Vortex Interactions}",
      journal = {\apj},
         year = 2026,
        month = sep,
       volume = {1008},
       number = {1},
          eid = {132},
        pages = {132},
          doi = {10.3847/1538-4357/ae8999},
       adsurl = {https://ui.adsabs.harvard.edu/abs/2026ApJ..1008..132D}
}

@ARTICLE{Danilovic2023,
       author = {{Danilovic}, S. and {Bj{\o}rgen}, J.~P. and {Leenaarts}, J. and {Rempel}, M.},
        title = "{Rapid blue- and redshifted excursions in H{\ensuremath{\alpha}} line profiles synthesized from realistic 3D magnetohydrodynamic simulations}",
      journal = {\aap},
         year = 2023,
        month = feb,
       volume = {670},
          eid = {A50},
        pages = {A50},
          doi = {10.1051/0004-6361/202244466},
archivePrefix = {arXiv},
       eprint = {2208.13749},
 primaryClass = {astro-ph.SR},
       adsurl = {https://ui.adsabs.harvard.edu/abs/2023A&A...670A..50D}
}

@ARTICLE{Sterling2015,
       author = {{Sterling}, Alphonse C. and {Moore}, Ronald L. and {Falconer}, David A. and {Adams}, Mitzi},
        title = "{Small-scale filament eruptions as the driver of X-ray jets in solar coronal holes}",
      journal = {\nat},
         year = 2015,
        month = jul,
       volume = {523},
       number = {7561},
        pages = {437-440},
          doi = {10.1038/nature14556},
archivePrefix = {arXiv},
       eprint = {1705.03373},
 primaryClass = {astro-ph.SR},
       adsurl = {https://ui.adsabs.harvard.edu/abs/2015Natur.523..437S}
}

@article{Wyper2017UniversalModel,
  title = {A Universal Model for Solar Eruptions},
  author = {Wyper, Peter F. and Antiochos, Spiro K. and DeVore, C. Richard},
  date = {2017-04},
  year = 2017,
  journal = {\nat},
  volume = {544},
  number = {7651},
  pages = {452--455},
  doi = {10.1038/nature22050}
}

@article{Pariat2009MODELSOLAR,
  author = {Pariat, E. and Antiochos, S. K. and DeVore, C. R.},
  title = {A {{MODEL FOR SOLAR POLAR JETS}}},
  journal = {\apj},
  year = 2009,
  month = jan,
  volume = {691},
  number = {1},
  pages = {61--74},
  doi = {10.1088/0004-637X/691/1/61}
}

@article{Shetye2021NatureHighfrequency,
  author = {Shetye, J. and Verwichte, E. and Stangalini, M. and Doyle, J. G.},
  title = {The {{Nature}} of {{High-frequency Oscillations Associated}} with {{Short-lived Spicule-type Events}}},
  journal = {\apj},
  year = 2021,
  month = nov,
  volume = {921},
  number = {1},
  pages = {30},
  doi = {10.3847/1538-4357/ac1a12}
}

@ARTICLE{Ni2026EnergyMass,
  author = {{Ni}, Lei and {Lin}, Jun and {Samanta}, Tanmoy and {Cheng}, Guanchong and {Wang}, Yifu and {Erd{\'e}lyi}, Robertus},
  title = "{Energy and Mass Transport Associated with Impulsive Spicular Flows in Solar Coronal Holes}",
  journal = {\apjl},
  year = 2026,
  month = mar,
  volume = {1000},
  number = {1},
  eid = {L24},
  pages = {L24},
  doi = {10.3847/2041-8213/ae4964},
  archivePrefix = {arXiv},
  eprint = {2602.19953},
  primaryClass = {astro-ph.SR}
}

@ARTICLE{Pereira2014,
  author = {{Pereira}, T.~M.~D. and {De Pontieu}, B. and {Carlsson}, M. and {Hansteen}, V. and {Tarbell}, T.~D. and {Lemen}, J. and {Title}, A. and {Boerner}, P. and {Hurlburt}, N. and {W{\"u}lser}, J.~P. and {Mart{\'\i}nez-Sykora}, J. and {Kleint}, L. and {Golub}, L. and {McKillop}, S. and {Reeves}, K.~K. and {Saar}, S. and {Testa}, P. and {Tian}, H. and {Jaeggli}, S. and {Kankelborg}, C.},
  title = "{An Interface Region Imaging Spectrograph First View on Solar Spicules}",
  journal = {\apjl},
  year = 2014,
  month = aug,
  volume = {792},
  number = {1},
  eid = {L15},
  pages = {L15},
  doi = {10.1088/2041-8205/792/1/L15},
  archivePrefix = {arXiv},
  eprint = {1407.6360},
  primaryClass = {astro-ph.SR}
}

@ARTICLE{Liu2019NC,
       author = {{Liu}, Jiajia and {Nelson}, Chris J. and {Snow}, Ben and {Wang}, Yuming and {Erd{\'e}lyi}, Robert},
        title = "{Evidence of ubiquitous Alfv{\'e}n pulses transporting energy from the photosphere to the upper chromosphere}",
      journal = {Nature Communications},
         year = 2019,
        month = aug,
       volume = {10},
          eid = {3504},
        pages = {3504},
          doi = {10.1038/s41467-019-11495-0},
       adsurl = {https://ui.adsabs.harvard.edu/abs/2019NatCo..10.3504L}
}

@ARTICLE{Kuniyoshi2025,
       author = {{Kuniyoshi}, Hidetaka and {Imada}, Shinsuke and {Yokoyama}, Takaaki},
        title = "{A Unified Picture of Swirl-driven Solar Coronal Heating: Magnetic Energy Supply and Dissipation}",
      journal = {\apjl},
         year = 2025,
        month = sep,
       volume = {990},
       number = {2},
          eid = {L71},
        pages = {L71},
          doi = {10.3847/2041-8213/adfc61},
archivePrefix = {arXiv},
       eprint = {2508.14459},
 primaryClass = {astro-ph.SR},
       adsurl = {https://ui.adsabs.harvard.edu/abs/2025ApJ...990L..71K}
}

@ARTICLE{Shibata1985,
       author = {{Shibata}, K. and {Uchida}, Y.},
        title = "{A Magnetodynamic Mechanism for the Formation of Astrophysical Jets. I. Dynamical Effects of the Relaxation of Nonlinear Magnetic Twists}",
      journal = {\pasj},
         year = 1985,
        month = mar,
       volume = {37},
       number = {1},
        pages = {31-46},
          doi = {10.1093/pasj/37.1.31},
       adsurl = {https://ui.adsabs.harvard.edu/abs/1985PASJ...37...31S}
}

@ARTICLE{Scalisi2021propagation,
       author = {{Scalisi}, Joseph and {Oxley}, William and {Ruderman}, Michael S. and {Erd{\'e}lyi}, Robertus},
        title = "{Propagation of Torsional Alfv{\'e}n Pulses in Zero-beta Flux Tubes}",
      journal = {\apj},
         year = 2021,
        month = apr,
       volume = {911},
       number = {1},
          eid = {39},
        pages = {39},
          doi = {10.3847/1538-4357/abe8db},
       adsurl = {https://ui.adsabs.harvard.edu/abs/2021ApJ...911...39S}
}

@ARTICLE{Scalisi2021reflection,
       author = {{Scalisi}, Joseph and {Ruderman}, Michael S. and {Erd{\'e}lyi}, Robertus},
        title = "{Reflection and Evolution of Torsional Alfv{\'e}n Pulses in Zero-beta Flux Tubes}",
      journal = {\apj},
         year = 2021,
        month = dec,
       volume = {922},
       number = {2},
          eid = {118},
        pages = {118},
          doi = {10.3847/1538-4357/ac2509},
       adsurl = {https://ui.adsabs.harvard.edu/abs/2021ApJ...922..118S}
}

@ARTICLE{Scalisi2023,
       author = {{Scalisi}, Joseph and {Ruderman}, Michael S. and {Erd{\'e}lyi}, Robertus},
        title = "{Generation of Vertical Flows by Torsional Alfv{\'e}n Pulses in Zero-beta Tubes with a Transitional Layer}",
      journal = {\apj},
         year = 2023,
        month = jul,
       volume = {951},
       number = {1},
          eid = {60},
        pages = {60},
          doi = {10.3847/1538-4357/acd9ae},
       adsurl = {https://ui.adsabs.harvard.edu/abs/2023ApJ...951...60S}
}

@article{Morton2025NA,
  title={Evidence for small-scale torsional Alfv{\'e}n waves in the solar corona},
  author={Morton, RJ and Gao, Y and Tajfirouze, E and Tian, H and Van Doorsselaere, T and Schad, TA},
  journal={Nature Astronomy},
  pages={1--12},
  year={2025},
  publisher={Nature Publishing Group UK London}
}

@ARTICLE{Gao2021,
       author = {{Gao}, Yuhang and {Li}, Fuyu and {Li}, Bo and {Cao}, Wenda and {Song}, Yongliang and {Tian}, Hui and {Guo}, Mingzhe},
        title = "{Possible Signature of Sausage Waves in Photospheric Bright Points}",
      journal = {\solphys},
         year = 2021,
        month = dec,
       volume = {296},
       number = {12},
          eid = {184},
        pages = {184},
          doi = {10.1007/s11207-021-01928-9},
archivePrefix = {arXiv},
       eprint = {2112.11756},
 primaryClass = {astro-ph.SR},
       adsurl = {https://ui.adsabs.harvard.edu/abs/2021SoPh..296..184G}
}

@ARTICLE{Park2016,
       author = {{Park}, S.-H. and {Tsiropoula}, G. and {Kontogiannis}, I. and {Tziotziou}, K. and {Scullion}, E. and {Doyle}, J.~G.},
        title = "{First simultaneous SST/CRISP and IRIS observations of a small-scale quiet Sun vortex}",
      journal = {\aap},
         year = 2016,
        month = feb,
       volume = {586},
          eid = {A25},
        pages = {A25},
          doi = {10.1051/0004-6361/201527440},
archivePrefix = {arXiv},
       eprint = {1512.06032},
 primaryClass = {astro-ph.SR},
       adsurl = {https://ui.adsabs.harvard.edu/abs/2016A&A...586A..25P}
}

@ARTICLE{Tziotziou2018,
       author = {{Tziotziou}, K. and {Tsiropoula}, G. and {Kontogiannis}, I. and {Scullion}, E. and {Doyle}, J.~G.},
        title = "{A persistent quiet-Sun small-scale tornado. I. Characteristics and dynamics}",
      journal = {\aap},
         year = 2018,
        month = oct,
       volume = {618},
          eid = {A51},
        pages = {A51},
          doi = {10.1051/0004-6361/201833101},
       adsurl = {https://ui.adsabs.harvard.edu/abs/2018A&A...618A..51T}
}

@ARTICLE{Shetye2019,
       author = {{Shetye}, Juie and {Verwichte}, Erwin and {Stangalini}, Marco and {Judge}, Philip G. and {Doyle}, J.~G. and {Arber}, Tony and {Scullion}, Eamon and {Wedemeyer}, Sven},
        title = "{Multiwavelength High-resolution Observations of Chromospheric Swirls in the Quiet Sun}",
      journal = {\apj},
         year = 2019,
        month = aug,
       volume = {881},
       number = {1},
          eid = {83},
        pages = {83},
          doi = {10.3847/1538-4357/ab2bf9},
       adsurl = {https://ui.adsabs.harvard.edu/abs/2019ApJ...881...83S}
}

@ARTICLE{Liu2019ASDA,
       author = {{Liu}, Jiajia and {Nelson}, Chris J. and {Erd{\'e}lyi}, Robertus},
        title = "{Automated Swirl Detection Algorithm (ASDA) and Its Application to Simulation and Observational Data}",
      journal = {\apj},
         year = 2019,
        month = feb,
       volume = {872},
       number = {1},
          eid = {22},
        pages = {22},
          doi = {10.3847/1538-4357/aabd34},
archivePrefix = {arXiv},
       eprint = {1804.02931},
 primaryClass = {astro-ph.SR},
       adsurl = {https://ui.adsabs.harvard.edu/abs/2019ApJ...872...22L}
}
\bibliographystyle{aasjournalv7}



\end{document}